\documentclass[copyright,creativecommons]{eptcs}
\providecommand{\event}{ACL2 Workshop 2026}

\usepackage[T1]{fontenc}
\usepackage{amsmath}
\usepackage{amssymb}
\usepackage{listings}
\usepackage{xcolor}
\usepackage{booktabs}
\usepackage{graphicx}

\let\oldtexttt\texttt
\renewcommand{\texttt}[1]{\oldtexttt{\hyphenchar\font=`\-#1}}
\lstdefinelanguage{ACL2Lisp}{
  morekeywords={defun,defthm,defthmd,if,cond,t,equal,let,let*,declare,xargs,guard,
    in-package,hints,Goal,induct,in-theory,enable,disable,use,instance,theorem,
    nonlinearp,include-book,dir,system},
  sensitive=true,
  morecomment=[l]{;},
}
\title{Mechanized Verification of $q$-Pulse Rectifier Voltage Equations\\
in ACL2(r): Certified Results and a Refined Roadmap\thanks{AI disclosure:
the ACL2(r) books, the numerical cross-check of
Section~\ref{sec:numerical} and substantial parts of the text of this paper
were developed with the assistance of Claude (Anthropic), mostly through the
AI coding agent Claude Code (see the Acknowledgments). The author reviewed and is responsible
for every theorem statement, proof script and the text; correctness of the
results rests solely on ACL2(r)'s own certification.}}

\author{
Pablo Oscar Cayuela
\institute{Universidad Tecnológica Nacional\\
Facultad Regional Córdoba, Argentina}
\email{pcayuela@frc.utn.edu.ar}
}

\def\titlerunning{Mechanized $q$-Pulse Rectifier Equations in ACL2(r)}
\def\authorrunning{P.\,O.\ Cayuela}

\begin{document}
\maketitle

\begin{abstract}
Closed-form expressions for the average and RMS output voltage of $q$-pulse
rectifiers are usually quoted topology by topology. We mechanize in ACL2(r) the
unified model of a companion paper~\cite{CayuelaParana2026}: master equations
built on the sampling function $Sa(x)=\sin(x)/x$, valid for uncontrolled,
semi-controlled and controlled rectifiers with any number $q$ of phases, except
the single-phase half-wave. Thirteen certified theorems give exact
values of $Sa$, confirm a three-phase bridge coefficient that a numerical check had corrected,
expose an inconsistency in a published table row, and prove three
semi-converter cross-checks. Most are instances of facts in the trigonometric
library, and the circuits are ideal; we also locate the differentiability fact
that the integral-based master theorem needs.
\end{abstract}

\section{Introduction}
\label{sec:intro}

Static rectifiers convert alternating current to direct current, and every
introductory power-electronics course characterizes them by two numbers: the
average output voltage $V_{DC}$\footnote{The Spanish companion work and the
certified books write $V_{CC}$ (\emph{corriente continua}) for $V_{DC}$; see
Section~\ref{sec:acl2r-dev}.}, which determines the useful DC component
delivered to the load, and the root-mean-square voltage $V_{RMS}$, from which
the ripple and the derived figures of merit (form factor, ripple factor,
harmonic distortion) follow. Textbooks and course notes typically present
these quantities topology by topology -- single-phase half-wave, single-phase
bridge, three-phase midpoint, three-phase bridge, and so on -- without
making explicit the common derivation that connects them, which makes both
verification and generalization to higher-order polyphase configurations
harder than it needs to be.

A companion paper~\cite{CayuelaParana2026} re-derives, from the defining
pulse integral, a single closed-form model for the $q$-pulse rectifier that
covers the uncontrolled, fully-controlled, and semi-controlled cases, for any
number $q$ of phases, as one pair of master equations in the form of the
sampling function $Sa$ (Section~\ref{sec:model}); the single-phase half-wave
rectifier is the one case it leaves out. (The ``$q$-pulse'' of the title follows
the companion work: here $q$ counts the phases feeding the rectifier, so a
midpoint rectifier has $q$ pulses per cycle and a bridge has $2q$.) Each
formula in that paper was checked twice:
algebraically, against known limiting cases and continuity between regimes,
and numerically, with the assistance of Claude (Anthropic), by reconstructing
the actual output waveform from its circuit definition and integrating it
directly -- a check independent of the closed-form expression under test,
described in Section~\ref{sec:numerical}. That numerical review is what
first caught the coefficient inconsistency discussed in
Section~\ref{sec:model}.

A numerical cross-check, however careful, is a finite sample of an infinite
claim: it increases confidence but is not a proof. An earlier version of
this paper proposed, as a roadmap for future work, taking the same equations
through a mechanized proof in ACL2(r), sketching -- but never submitting to
the theorem prover -- the shape such a development might take. This paper
reports what happened when that roadmap was actually carried out.
Section~\ref{sec:acl2r-dev} presents thirteen theorems, all certified,
covering the exact-value algebraic layer of the roadmap: the sampling
function's exact values, the per-topology instantiation of the master
equations (including a formal confirmation of the coefficient error and a
new inconsistency this mechanization itself surfaced), and the semi-converter
cross-checks. Section~\ref{sec:integral-roadmap} revisits, with the benefit
of that experience, the harder integral-based master theorem the original
roadmap also proposed, and reports a more precise picture of what is and is
not already available in the ACL2(r) community books for that purpose.

\begin{figure}[!htbp]
\centering
\includegraphics[width=0.95\linewidth]{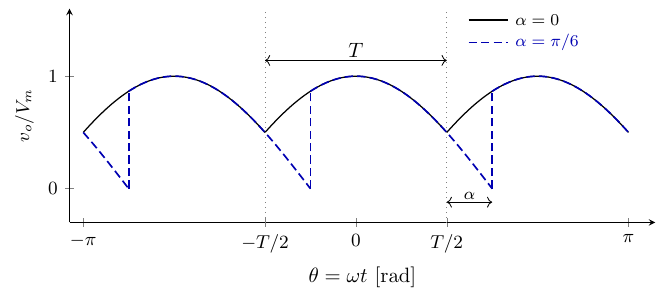}
\caption{Output voltage pulse train of the model, here for the three-phase
midpoint rectifier ($q=3$, $T=2\pi/3$): segments of cosines of peak $V_m$ over $[-T/2,T/2]$ in the
uncontrolled case ($\alpha=0$, solid) and over the window delayed by the
firing angle $\alpha$ ($\alpha=\pi/6$, dashed). Redrawn after Fig.~1
of~\cite{CayuelaParana2026}, which gives the derivation of the master
equations.}
\label{fig:pulse}
\end{figure}

\begin{figure}[!htbp]
\centering
\includegraphics[width=0.6\linewidth]{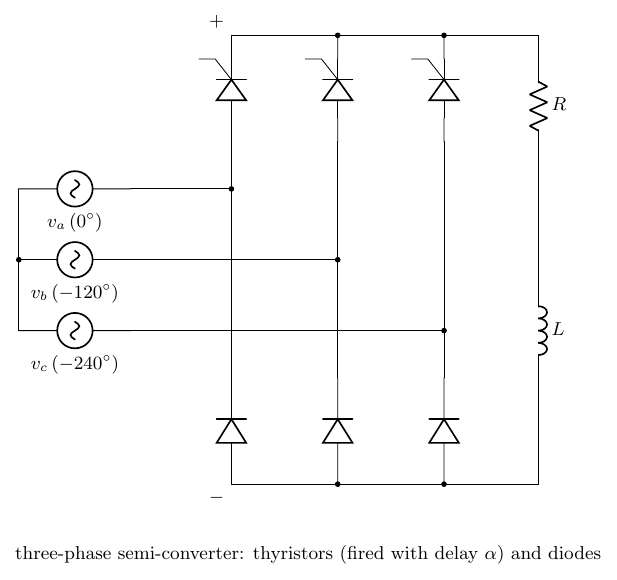}
\caption{Three-phase semi-converter: the positive group is made of three
thyristors, fired with delay $\alpha$, and the negative group of three
diodes that commutate naturally. Balanced three-phase source, ideal devices
(Section~\ref{sec:assumptions}). The case split at $\alpha=\pi/3$ and its
derivation are in~\cite{CayuelaParana2026}.}
\label{fig:semiconv}
\end{figure}

\paragraph{Relation to earlier publications.} This work was first published
in Spanish at CVM~2026, in two parts: the derivation by hand of the model from
the defining pulse integral, with its numerical cross-validation~\cite{CayuelaParana2026},
and an initial ACL2(r) verification of it~\cite{CayuelaCVMIA604}. The present
paper is the English account of that mechanization and reports the same
thirteen theorems. This version adds circuit diagrams of the topologies
(Figs.~\ref{fig:pulse}--\ref{fig:multi}), states the modeling assumptions
explicitly (Section~\ref{sec:assumptions}), and clarifies which results are
instances of facts already in the trigonometric library
(Section~\ref{sec:acl2r-dev}).

\section{Background: ACL2 and ACL2(r)}
\label{sec:background}

ACL2~\cite{KaufmannManoliosMoore2000,ACL2Home} is both a programming
language -- an applicative subset of Common Lisp -- and a first-order theorem
prover for that language, built on the rationals: every ACL2 object is a
rational number, a symbol, a string, a character, or a cons of ACL2 objects,
and there is no built-in notion of a real or complex number. This is not an
obstacle for most hardware- and software-verification work, but it is an
obstacle for a paper whose central objects are $\sin$, $\cos$, and a firing
angle $\alpha$ ranging continuously over $[0,\pi]$.

ACL2(r)~\cite{GamboaKaufmann2001} is an extension of ACL2 that admits the
real and complex numbers via nonstandard analysis. Rather than axiomatizing
the reals directly, ACL2(r) extends the rationals with infinitesimal and
unlimited (nonstandard) elements and defines the standard reals as the
standard parts of limited nonstandard rationals. This lets ACL2(r) express
classically continuous notions -- limits, derivatives, definite integrals --
as first-order statements about all extensions of the rationals, using
predicates such as \texttt{standardp}, \texttt{i-close} (infinitesimal
closeness), and \texttt{standard-part}. ACL2(r) was originally developed by
Gamboa to give a structured, mechanized correctness proof of the Fast Fourier
Transform~\cite{Gamboa1999}, and the accompanying community books already
include a theory of the elementary transcendental functions (\texttt{acl2-sine},
\texttt{acl2-cosine}, their standard identities, and exact values at
rational multiples of $\pi$) in \texttt{books/nonstd/nsa/trig.lisp}, as well
as a nonstandard formalization of the Riemann integral with a version of the
Fundamental Theorem of Calculus in \texttt{books/nonstd/integrals}. Also
relevant to a rectifier's output waveform -- which, as
Section~\ref{sec:model} recalls, is itself built from a periodic train of
cosine pulses -- ACL2(r) already has a formalization of basic Fourier-series
properties~\cite{ChauKaufmannHunt2015}, though we do not use it directly
here.

\section{A Unified Model for $q$-Pulse Rectifiers}
\label{sec:model}

\subsection{The Sampling Function and the Master Equations}

Consider a rectifier that delivers, under continuous conduction, an output
built from cosine segments of the supply voltage. Each pulse has peak
amplitude $V_m$ and angular width $T$; pulses follow one another with no dead
time, so the output is periodic with period $T$. Two families cover most
practical configurations. In midpoint rectifiers with $q$ phases,
$T=2\pi/q$ and $V_m$ is the peak phase-to-neutral voltage. In bridge
rectifiers, $T=\pi/q$ ($2q$ pulses per cycle) and $V_m$ is the peak of the
line-to-line voltage that commutates ($\sqrt3$ times the phase peak in a
symmetric three-phase system). Here $q$ is the number of secondary phase
voltages that feed the rectifier; a center tap doubles it. The firing angle
$\alpha$ -- zero in the uncontrolled case -- measures the conduction delay
with respect to natural commutation. The single-phase half-wave rectifier is
the $q=1$ member of the midpoint family ($T=2\pi$), but it is outside the
model, which assumes continuous conduction with no dead time.

With this model, every quantity of interest reduces to evaluating the
sampling function
\begin{equation}
  Sa(x) = \frac{\sin(x)}{x}
  \label{eq:sa}
\end{equation}
at different arguments ($Sa$ is the unnormalized sinc, not the DSP sinc
$\sin(\pi x)/(\pi x)$). Integrating one pulse over its own width gives the
average (uncontrolled) output voltage, $V_{DC}=V_m\cdot Sa(T/2)$, and, using
$\cos^2 x = (1+\cos 2x)/2$, the RMS voltage
$V_{RMS}=V_{mRMS}\cdot\sqrt{1+Sa(T)}$, where $V_{mRMS}=V_m/\sqrt2$ (our notation: the RMS value of a sinusoid of peak
$V_m$). Delaying
the firing instant by $\alpha$ shifts the conduction window to
$[\alpha-T/2,\alpha+T/2]$ without changing its width; repeating the same
integrals over the shifted window yields the two master equations from which
every controlled and semi-controlled case in this paper is instantiated:
\begin{align}
  V_{DC}(\alpha) &= V_m\cdot Sa(T/2)\cdot\cos\alpha, \label{eq:vdc-master}\\
  V_{RMS}(\alpha) &= V_{mRMS}\cdot\sqrt{1+Sa(T)\cdot\cos 2\alpha}.
  \label{eq:vrms-master}
\end{align}

\paragraph{General form and parameters.} The two equations above are the
controlled regime. With the regime functions $f_{AV}$ and $f_{RMS}$,
\begin{align}
  V_{DC}(\alpha) &= V_m\cdot Sa(T/2)\cdot f_{AV}(\alpha), \label{eq:vdc-general}\\
  V_{RMS}(\alpha) &= V_{mRMS}\cdot\sqrt{1+Sa(T)\cdot f_{RMS}(\alpha)},
  \label{eq:vrms-general}
\end{align}
the same form covers the uncontrolled and semi-controlled regimes too.
Tables~\ref{tab:params} and~\ref{tab:regimes} list the parameters. The family fixes
$(V_m,T,V_{mRMS})$, the regime fixes $(f_{AV},f_{RMS})$, and a rectifier is an
instance once one choice is made in each part. This is the generalization
method of the paper. Two rectifiers with the same $T$ and $V_m$, such as a
$q$-phase bridge and a $2q$-phase midpoint, have the same equations. The
semi-controlled rows were derived for the three-phase semi-converter, and its
$f_{RMS}$ changes form at $\alpha=\pi/3$
(Section~\ref{sec:semiconv-case-split}).

\begin{table}[h]
\centering
\begin{tabular}{lccc}
\toprule
Family & $V_m$ & $T$ & $V_{mRMS}$ \\
\midrule
Midpoint & $V_{max}$ & $2\pi/q$ & $V_{max}/\sqrt2$ \\
Bridge & $\sqrt3\,V_{max}\,^\ast$ & $\pi/q$ & $V_m/\sqrt2$ \\
\bottomrule
\end{tabular}
\caption{Family parameters of Eqs.~\eqref{eq:vdc-general}--\eqref{eq:vrms-general}.
$q$ is the number of secondary phase voltages feeding the rectifier (a center
tap doubles $q$), and $V_{max}$ is the peak of one source.
$^\ast$For $q=3$ it is the line-to-line peak; for the single-phase bridge
($q=1$), $V_m=V_{max}$.}
\label{tab:params}
\end{table}

\begin{table}[h]
\centering
\begin{tabular}{lcc}
\toprule
Regime & $f_{AV}(\alpha)$ & $f_{RMS}(\alpha)$ \\
\midrule
Uncontrolled & $1$ & $1$ \\
Semi-controlled, $\alpha\le\pi/3$ & $(1+\cos\alpha)/2$ & $\cos^2\alpha$ \\
Semi-controlled, $\alpha>\pi/3$ & $(1+\cos\alpha)/2$ & $(\pi/3-\alpha+\tfrac12\sin2\alpha)/\sqrt3$ \\
Controlled & $\cos\alpha$ & $\cos2\alpha$ \\
\bottomrule
\end{tabular}
\caption{Regime functions of Eqs.~\eqref{eq:vdc-general}--\eqref{eq:vrms-general}.
One row of each of the two tables is chosen. The semi-controlled rows are for
the three-phase semi-converter ($T=\pi/3$); the last $f_{RMS}$ is
Eq.~\eqref{eq:vrms-semiconv-2} written in this form. The identifiers
\texttt{fAV} and \texttt{fRMS} in the headers of the books are $f_{AV}$ and
$f_{RMS}$.}
\label{tab:regimes}
\end{table}

\paragraph{Relation to textbook results.} At $\alpha=0$ and for the midpoint
family, Eqs.~\eqref{eq:vdc-master}--\eqref{eq:vrms-master} reduce to the
classical $q$-pulse results $V_{DC}=V_m\,(q/\pi)\sin(\pi/q)$ and
$V_{RMS}=V_m\,[(q/2\pi)(\pi/q+\tfrac12\sin(2\pi/q))]^{1/2}$ (Rashid~\cite{Rashid2014},
4th ed., Eqs.~(3.25) and (3.26), p.~120; Eq.~(3.30), p.~122). The controlled
three-phase bridge and the three-phase semi-converter are classical too
(Section~\ref{sec:instantiations} below). In the textbooks, however, each result is
stated for one topology at a time. What the model states is a single pair of
equations, in the form of the sampling function, that contains all of them:
uncontrolled, semi-controlled and controlled rectifiers, midpoint or bridge,
for any $q$, through the one parameter $T$. The single-phase half-wave
rectifier is the exception. In Rashid's notation $V_m$ is the peak phase
voltage, which is our $V_{max}$, and his $q$ is the number of pulses per
cycle, which for a bridge is $2q$ in our notation.

\subsection{Instantiations}
\label{sec:instantiations}

For the three-phase midpoint rectifier ($q=3$, $T=2\pi/3$, $V_m=V_{max}$,
the phase-to-neutral peak), Eqs.~\eqref{eq:vdc-master}--\eqref{eq:vrms-master}
give
\begin{align}
  V_{DC} &= \frac{3\sqrt3}{2\pi}V_{max}\cos\alpha, \label{eq:vdc-midpoint}\\
  V_{RMS} &= V_{mRMS}\cdot\sqrt{1+\frac{3\sqrt3}{4\pi}\cos 2\alpha}.
  \label{eq:vrms-midpoint}
\end{align}
For the three-phase bridge ($q=3$, $T=\pi/3$, $V_m=\sqrt3\,V_{max}$, the
line-to-line peak), the same master equations give
\begin{align}
  V_{DC} &= \frac{3\sqrt3}{\pi}V_{max}\cos\alpha, \label{eq:vdc-bridge}\\
  V_{RMS} &= V_{mRMS}\cdot\sqrt{1+\frac{3\sqrt3}{2\pi}\cos 2\alpha}.
  \label{eq:vrms-bridge}
\end{align}
Eq.~\eqref{eq:vrms-bridge} is the formula discussed in
Section~\ref{sec:numerical}: an earlier version of our own formula used the
midpoint coefficient $3\sqrt3/4\pi$ of Eq.~\eqref{eq:vrms-midpoint} in place of the
correct $3\sqrt3/2\pi=Sa(\pi/3)$, an error the numerical cross-check exposed
and that Section~\ref{sec:findings} confirms exactly, as an ACL2(r) theorem.
Eqs.~\eqref{eq:vdc-bridge}--\eqref{eq:vrms-bridge} are Rashid's
Eqs.~(10.15) and (10.17)~\cite{Rashid2014} (4th ed., pp.~539--540), with his
$V_m$ equal to our $V_{max}$. The number $3\sqrt3/4\pi$ also appears in his
Eq.~(10.17), but inside $\tfrac12+\dots$; in the normalization $1+\dots$ used
here the same term has coefficient $3\sqrt3/2\pi$, so the value of the
coefficient depends on the normalization.

\subsection{The Semi-Converter: A Case Split at $\alpha=\pi/3$}
\label{sec:semiconv-case-split}

The three-phase semi-converter replaces half the switches of a fully
controlled bridge with diodes: three thyristors, fired with delay $\alpha$,
form the positive group, and three diodes, commutating naturally, form the
negative group. With $T=\pi/3$ and $V_m=\sqrt3\,V_{max}$ (the same family as
Eqs.~\eqref{eq:vdc-bridge}--\eqref{eq:vrms-bridge}), the average voltage is a
single expression valid for every $\alpha$,
\begin{equation}
  V_{DC} = \frac{3\sqrt3}{2\pi}V_{max}\,(1+\cos\alpha), \label{eq:vdc-semiconv}
\end{equation}
because $V_{DC}$ depends only on the area under the curve; the same mean is given
by Rashid~\cite{Rashid2014}, Eq.~(14.25), p.~718. The RMS voltage,
in contrast, depends on the exact shape of the pulse, which changes
qualitatively at $\alpha=\pi/3$: for $\alpha\le\pi/3$ the thyristor and the
diode overlap as in an ordinary bridge, whereas for $\alpha>\pi/3$ a
free-wheeling diode appears that truncates the pulse early and holds the
output at zero for part of the cycle. This gives two branches,
\begin{align}
  V_{RMS} &= \sqrt3\,V_{max}\cdot\sqrt{\tfrac{3}{4\pi}\left(\tfrac{2\pi}{3}+\sqrt3\cos^2\alpha\right)}, & \alpha\le\pi/3, \label{eq:vrms-semiconv-1}\\
  V_{RMS} &= \sqrt3\,V_{max}\cdot\sqrt{\tfrac{3}{4\pi}\left(\pi-\alpha+\tfrac12\sin 2\alpha\right)}, & \alpha>\pi/3. \label{eq:vrms-semiconv-2}
\end{align}
Three cross-checks support this case split: (i) Eqs.~\eqref{eq:vrms-semiconv-1}
and~\eqref{eq:vrms-semiconv-2} agree exactly at $\alpha=\pi/3$; (ii) the
value of Eq.~\eqref{eq:vrms-semiconv-1} at $\alpha=0$ reproduces the
uncontrolled three-phase bridge, Eq.~\eqref{eq:vrms-bridge}; and (iii) the
value of Eq.~\eqref{eq:vrms-semiconv-2} at $\alpha=\pi$ gives $V_{RMS}=0$,
consistent with $V_{DC}=0$ in Eq.~\eqref{eq:vdc-semiconv}. All three are
proved as exact ACL2(r) theorems in Section~\ref{sec:semiconv-mechanized}.

\subsection{Generalization by Topology}
\label{sec:table}

Applying the master equations to the usual rectifier families gives
Table~\ref{tab:generalized}. The six-phase midpoint rectifier
coincides with the three-phase bridge: both produce six pulses per cycle and
hence the same load-side waveform. The single-phase
bridge row is printed here with its RMS entry \emph{corrected}
(marked~$^\dagger$) from the value in~\cite{CayuelaParana2026}; see
Section~\ref{sec:findings} for why the original entry was inconsistent with
the master equation and how the correction was found.

\begin{table}[h]
\centering
\begin{tabular}{lccc}
\toprule
Topology & $q$ & $V_{DC}(\alpha)$ & $V_{RMS}(\alpha)/V_{mRMS}$ \\
\midrule
Single-phase bridge & 1 & $(2/\pi)V_{max}\cos\alpha$ & $1$ $^\dagger$ \\
Two-phase midpoint (center-tapped) & 2 & $(2/\pi)V_{max}\cos\alpha$ & $1$ $^\dagger$ \\
Three-phase midpoint & 3 & $(3\sqrt3/2\pi)V_{max}\cos\alpha$ & $\sqrt{1+(3\sqrt3/4\pi)\cos2\alpha}$ \\
Three-phase bridge (6-pulse) & 3 & $(3\sqrt3/\pi)V_{max}\cos\alpha$ & $\sqrt{1+(3\sqrt3/2\pi)\cos2\alpha}$ \\
Six-phase midpoint (6-pulse) & 6 & $(3\sqrt3/\pi)V_{max}\cos\alpha$ & $\sqrt{1+(3\sqrt3/2\pi)\cos2\alpha}$ \\
Twelve-pulse (two 3-ph.\ bridges) & 6 & $(6/\pi)\sin(\pi/12)\sqrt3V_{max}\cos\alpha$ & $\sqrt{1+Sa(\pi/6)\cos2\alpha}$ \\
\bottomrule
\end{tabular}
\caption{Generalized formulas by topology, all instances of the master
equations~\eqref{eq:vdc-master}--\eqref{eq:vrms-master}. $^\dagger$Corrected
from a firing-angle-dependent value; see Section~\ref{sec:findings}.
$q$ is the number of secondary phase voltages feeding the rectifier (a center
tap doubles $q$): midpoint rows have
$T=2\pi/q$ and bridge rows $T=\pi/q$, so a $q$-phase bridge and a
$2q$-phase midpoint rectifier have the same period $T$ (hence the same
$V_{DC}$ and $V_{RMS}/V_{mRMS}$ for the same pulse peak $V_m$).
$V_{max}$ is the peak of one source of the supply, i.e.\ the
phase-to-neutral voltage; in the two-phase row, the peak of each half
of the center-tapped secondary. In the six-phase row, $V_{max}$ is that of the
equivalent three-phase bridge. The
last two rows are not instantiations checked in
Section~\ref{sec:acl2r-dev}: their $V_m$ does not come from a direct
substitution into the two-family model above, but from an additional
circuit-topology argument (transformer winding configuration) that this
mechanization does not formalize.}
\label{tab:generalized}
\end{table}

\begin{figure}[!htbp]
\centering
\includegraphics[width=\linewidth]{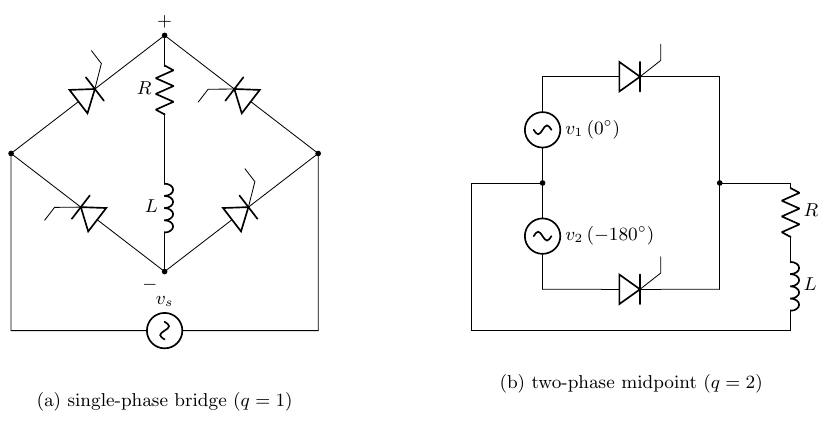}
\caption{Single-phase configurations of the model: (a)~single-phase bridge
($q=1$, $T=\pi$) and (b)~two-phase midpoint rectifier with a center-tapped
secondary ($q=2$, $T=\pi$). Section~\ref{sec:findings} shows that, in the
model, both are the same instantiation of the master equations. The sources
are $v_k=V_{max}\cos(\omega t+\varphi_k)$, with the angles $\varphi_k$ shown in
parentheses. Ideal devices; derivations in~\cite{CayuelaParana2026}.}
\label{fig:single}
\end{figure}

\begin{figure}[!htbp]
\centering
\includegraphics[width=0.72\linewidth]{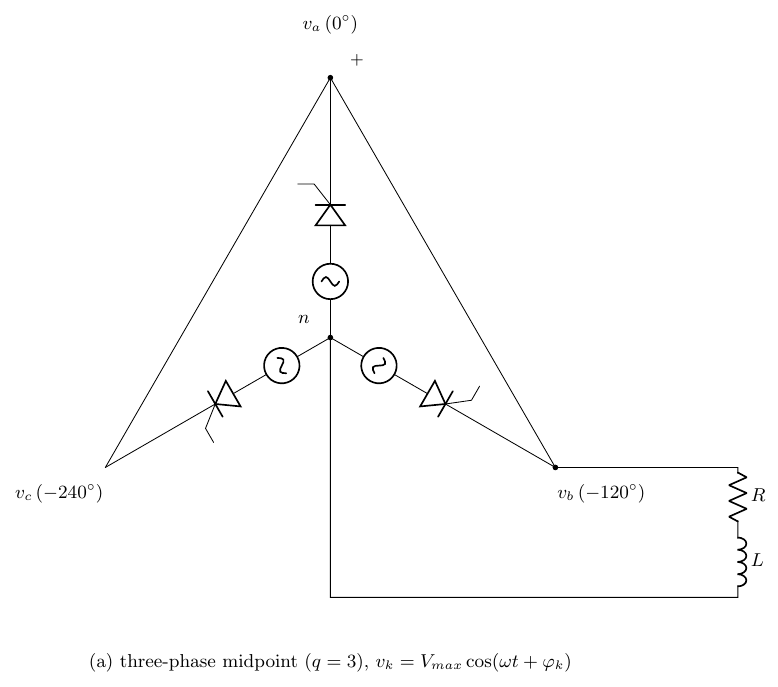}\\[4pt]
\includegraphics[width=0.55\linewidth]{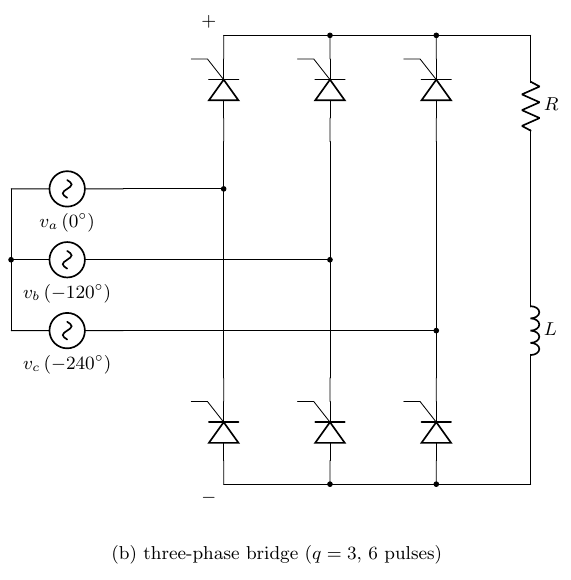}
\caption{Three-phase configurations: (a)~midpoint rectifier ($q=3$,
$T=2\pi/3$, $V_m=V_{max}$) and (b)~bridge ($q=3$, $T=\pi/3$,
$V_m=\sqrt3\,V_{max}$). Balanced three-phase source, with
$v_k=V_{max}\cos(\omega t+\varphi_k)$ and the angles $\varphi_k$ shown in
parentheses; $n$ is the midpoint. Ideal devices; derivations
in~\cite{CayuelaParana2026}.}
\label{fig:three}
\end{figure}

\begin{figure}[!htbp]
\centering
\includegraphics[width=0.95\linewidth]{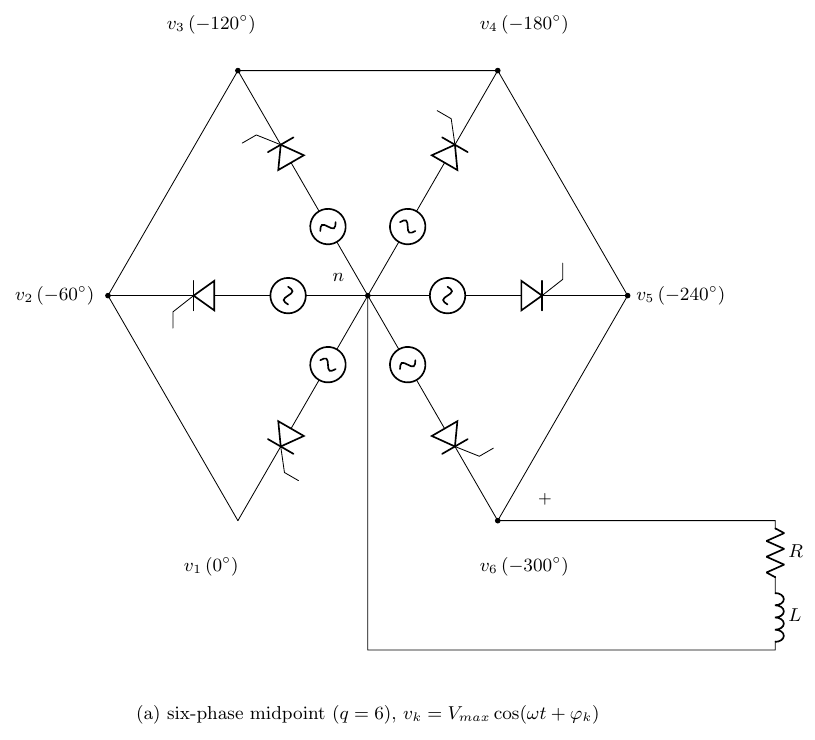}\\[4pt]
\includegraphics[width=0.8\linewidth]{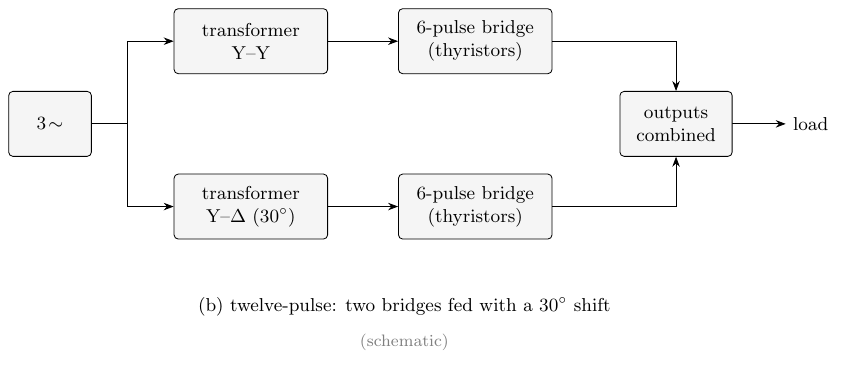}
\caption{The two topologies of the last rows of Table~\ref{tab:generalized},
which this mechanization does not instantiate: (a)~six-phase midpoint
($q=6$) and (b)~twelve-pulse arrangement, two six-pulse bridges fed with a
$30^\circ$ phase shift. In (a), $n$ is the midpoint and the sources are
$v_k=V_{max}\cos(\omega t+\varphi_k)$, with the angles $\varphi_k$ shown in
parentheses. Panel~(b) is a schematic: how the two outputs are
combined is not part of the model.}
\label{fig:multi}
\end{figure}

Figures~\ref{fig:single}--\ref{fig:multi} show the circuit of each topology of
Table~\ref{tab:generalized}, in the fully controlled form. Replacing the
thyristors by diodes gives the uncontrolled rectifier ($\alpha=0$).

\subsection{Modeling Assumptions}
\label{sec:assumptions}

The model, and hence every theorem below, describes the \emph{ideal} circuit:
(i)~diodes and thyristors are ideal switches, with zero forward voltage drop
and instantaneous commutation; (ii)~the supply is an ideal balanced sinusoidal
source, with no source impedance and therefore no commutation overlap; and
(iii)~the load current is continuous. A real silicon diode drops about
$0.7$~V when it conducts, as one reviewer noted, and the current path of a
bridge crosses two devices. For the supply voltages at which three-phase
rectifiers are normally operated, above $100$~V, this is a small but non-zero
correction to $V_{DC}$ and $V_{RMS}$. It is not modeled here, and the
theorems say nothing about it.

\section{Numerical Cross-Validation, with Claude}
\label{sec:numerical}

Before proposing a mechanized proof, the companion
paper~\cite{CayuelaParana2026} checked Eqs.~\eqref{eq:vdc-master}%
--\eqref{eq:vrms-semiconv-2} against a source of truth that does not go
through the closed forms at all: a direct numerical integration (trapezoidal
rule, $2\times10^5$ points) of the rectifier's output waveform, reconstructed
from its circuit definition. This review was carried out with the
assistance of Claude (Anthropic): given the hand-derived formulas, Claude
independently reconstructed each rectifier waveform from its circuit
definition, computed $V_{DC}$ and $V_{RMS}$ by direct numerical integration,
and compared the result against the closed forms across the full range of
$\alpha$. That comparison matched to five significant figures everywhere
except for Eq.~\eqref{eq:vrms-bridge}, where the closed form using the
(incorrect) midpoint coefficient $3\sqrt3/4\pi$ disagreed with the
reconstructed-waveform value, while the corrected coefficient $3\sqrt3/2\pi$
agreed -- consistent with the textbook value
$V_{RMS}\approx1.6554\,V_{max}$ for the uncontrolled three-phase bridge
(Rashid~\cite{Rashid2014}, 4th ed., Eq.~(3.34), p.~124). The average value of
Eq.~\eqref{eq:vdc-bridge} at $\alpha=0$ likewise agrees with
$V_{do}=(3/\pi)\sqrt2\,V_{LL}=1.35\,V_{LL}$ of Mohan, Undeland and
Robbins~\cite{MohanUndelandRobbins2003} (3rd ed., Section~5-6, Eq.~(5-68),
p.~105), since $\sqrt2\,V_{LL}=\sqrt3\,V_{max}$.
The transition between the semi-converter's two regimes was likewise
perfectly smooth in the reconstructed waveform, with no adjustment needed at
the case-split boundary.

This numerical check is deliberately independent of the algebra that
produced the closed forms, which is exactly why it caught the coefficient
error of Section~\ref{sec:instantiations}. It is, however, a finite-sample
check: it establishes agreement at a handful of values of $\alpha$ per
topology, not for every real $\alpha$ in $[0,\pi]$. The rest of this paper
reports on closing that gap with a machine-checked proof.

\section{A Mechanized ACL2(r) Development}
\label{sec:acl2r-dev}

We now report the ACL2(r) development itself: thirteen theorems, plus
two auxiliary lemmas used only in hints (fifteen \texttt{defthm} forms in
all, listed in Table~\ref{tab:theorems}), organized into three books, all certified (\texttt{cert.pl} reports
no errors) and publicly available as~\cite{CayuelaACL2RectifiersGitHub2026}.
Unlike the pseudocode sketches an earlier version of this paper proposed
here, every form shown below is copied verbatim from the certified book and
was accepted by ACL2(r) with ``Q.E.D.'' The books are also part of the ACL2
community books, in \texttt{[books]/workshops/2026/cayuela-rectifiers/}.

\paragraph{Naming in the books.} The books keep the Spanish names of the
original work, and they cannot be renamed now that they are in the community
books. \texttt{VCC} (as in \texttt{eq12-VCC-bridge-3ph-coefficient}) is
$V_{DC}$, from \emph{corriente continua}; \texttt{bifasico} (as in
\texttt{bifasico-T-coincides}) means two-phase. The Spanish titles of the
companion works are translated in the bibliography. $Sa$ is the sampling
function, $\sin(x)/x$ (the unnormalized sinc).

\paragraph{What these theorems are, and are not.} Most of the thirteen
theorems are instances of facts that \texttt{nonstd/nsa/trig.lisp} already
establishes: the library proves the exact values of \texttt{acl2-sine} and
\texttt{acl2-cosine} at the multiples of $\pi/6$, $\pi/4$ and $\pi/3$ that we
use, and the theorems combine them with the definition of $Sa$ and with the
arithmetic of the master equations. The two values we need that the library
does not state, $\sin(2\pi/3)$ and $\cos(2\pi/3)$, are derived from library
lemmas (Section~\ref{sec:sa-values}). In this sense ACL2(r) is used as an exact
calculator: each theorem evaluates an expression in trigonometric functions at
a specific argument. We claim neither new trigonometry nor a new proof
technique. What the mechanization adds to the numerical cross-check of
Section~\ref{sec:numerical} is exactness -- equalities between irrational
values, not agreement to five significant figures -- and, as a by-product, the
findings of Section~\ref{sec:findings}. The part of this paper that goes
beyond evaluation is the survey of Section~\ref{sec:integral-roadmap}. No
hypothesis about $\sqrt3$ is assumed anywhere: it is \texttt{(acl2-sqrt 3)}, a
real number whose square the library proves to be $3$. The only function the
books define, \texttt{sa}, has an unverified guard, because its body calls
\texttt{acl2-sine}, whose guard the library does not verify.

\begin{table}[t]
\centering
\small
\caption{The fifteen certified \texttt{defthm} forms. The two marked
$^\dagger$ are auxiliary lemmas, used only in hints; the other thirteen are
the theorems referred to in the text.}
\label{tab:theorems}
\begin{tabular}{@{}lll@{}}
\toprule
Book & Event & Statement \\
\midrule
\texttt{00} & \texttt{sine-2pi/3} & $\sin(2\pi/3)=\sqrt3/2$ \\
 & \texttt{cosine-2pi/3}$^\dagger$ & $\cos(2\pi/3)=-1/2$ \\
 & \texttt{sa-pi/3} & $Sa(\pi/3)\cdot2\pi=3\sqrt3$ \\
 & \texttt{sa-2pi/3} & $Sa(2\pi/3)\cdot4\pi=3\sqrt3$ \\
 & \texttt{sa-pi/6} & $Sa(\pi/6)\cdot\pi=3$ \\
 & \texttt{sa-pi/2} & $Sa(\pi/2)\cdot\pi=2$ \\
 & \texttt{sa-pi-val} & $Sa(\pi)=0$ \\
\midrule
\texttt{01} & \texttt{eq12-VCC-bridge-3ph-coefficient} & $\sqrt3\,Sa(\pi/6)\cdot\pi=3\sqrt3$ \\
 & \texttt{bridge-vs-midpoint-Sa-differ} & $Sa(\pi/3)\neq Sa(2\pi/3)$ \\
 & \texttt{bifasico-T-coincides} & $\pi/1=2\pi/2$ \\
 & \texttt{sqrt-1/2-not-1}$^\dagger$ & $\sqrt{1/2}\neq1$ \\
 & \texttt{q1-table-VRMS-row-inconsistent-}\ldots & $Sa(\pi)=0$ and $\sqrt{1+\cos(2\pi/3)}\neq1$ \\
\midrule
\texttt{02} & \texttt{semiconv-continuity-at-pi/3} & $\sqrt3\cos^2(\pi/3)=\tfrac12\sin(2\pi/3)$ \\
 & \texttt{semiconv-alpha-0-matches-bridge} & $\tfrac{3}{4\pi}\bigl(\tfrac{2\pi}{3}+\sqrt3\cos^2 0\bigr)=\tfrac12\bigl(1+\tfrac{3\sqrt3}{2\pi}\cos0\bigr)$ \\
 & \texttt{semiconv-alpha-pi-zero} & $\pi-\pi+\tfrac12\sin(2\pi)=0$ \\
\bottomrule
\end{tabular}
\end{table}

\subsection{Exact Values of the Sampling Function}
\label{sec:sa-values}

The sampling function of Eq.~\eqref{eq:sa} is defined directly, with the
standard $Sa(0)=1$ convention:
\begin{lstlisting}
(defun sa (x) (if (equal x 0) 1 (/ (acl2-sine x) x)))
\end{lstlisting}
\texttt{nonstd/nsa/trig.lisp} already proves the exact value of
\texttt{acl2-sine} and \texttt{acl2-cosine} at rational multiples of $\pi$
that are multiples of $\pi/6$, $\pi/4$, or $\pi/3$ -- e.g.\ \texttt{sine-pi/3}
gives $\sin(\pi/3)=\sqrt3/2$ -- but not at $2\pi/3$, which the three-phase
midpoint instantiation needs and which is not literally one of those base
cases. It is derived here from $\sin(\pi-x)=\sin(x)$
(\texttt{sin-pi-x}):
\begin{lstlisting}
(defthm sine-2pi/3
  (equal (acl2-sine (* 2/3 (acl2-pi))) (/ (acl2-sqrt 3) 2))
  :hints (("Goal" :use ((:instance sin-pi-x (x (* 1/3 (acl2-pi))))
                         sine-pi/3
                         (:instance (:theorem (equal (* 2/3 (acl2-pi))
                                                      (+ (acl2-pi) (- (* 1/3 (acl2-pi))))))))
                  :in-theory nil)))
\end{lstlisting}
The auxiliary lemma \texttt{cosine-2pi/3}, $\cos(2\pi/3)=-1/2$, is derived the
same way from $\cos(\pi-x)=-\cos x$ (\texttt{cos-pi-x}).
With this and the base cases from \texttt{nonstd/nsa/trig.lisp}, and after
including \texttt{arithmetic-5/top} -- needed throughout for ACL2 to
simplify divisions by rational multiples of the (irrational, opaque)
constant \texttt{(acl2-pi)}, which the default arithmetic theory does not do
-- five exact values of $Sa$ are proved, one per argument the paper's worked
examples need. Two representative examples:
\begin{lstlisting}
(defthm sa-pi/3
  (equal (* (sa (* 1/3 (acl2-pi))) 2 (acl2-pi))
         (* 3 (acl2-sqrt 3)))
  :hints (("Goal" :use (sine-pi/3 pi-between-2-4)
                  :in-theory (enable sa))))

(defthm sa-pi-val
  (equal (sa (acl2-pi)) 0)
  :hints (("Goal" :use (sine-pi) :in-theory (enable sa))))
\end{lstlisting}
(the multiply-through form of \texttt{sa-pi/3} -- stating
$Sa(\pi/3)\cdot2\pi=3\sqrt3$ rather than $Sa(\pi/3)=3\sqrt3/(2\pi)$ directly
-- is a presentation choice that keeps $\pi$ out of the denominators; the
direct form is also provable, with the same hints and
\texttt{arithmetic-5} loaded). The five values proved are $Sa(\pi/6)$, $Sa(\pi/3)$,
$Sa(2\pi/3)$, $Sa(\pi/2)$, and $Sa(\pi)$, which between them supply every
coefficient in Eqs.~\eqref{eq:vdc-midpoint}--\eqref{eq:vrms-bridge} and the
first row of Table~\ref{tab:generalized}.

\subsection{Topology Instantiation: Two Confirmed Findings}
\label{sec:findings}

With the exact $Sa$-values in hand, instantiating the master equations at a
given topology is direct substitution. The three-phase bridge's $V_{DC}$
coefficient of Eq.~\eqref{eq:vdc-bridge}, for instance, is
$\sqrt3\cdot Sa(\pi/6)=3\sqrt3/\pi$:
\begin{lstlisting}
(defthm eq12-VCC-bridge-3ph-coefficient
  (equal (* (acl2-sqrt 3) (sa (* 1/6 (acl2-pi))) (acl2-pi))
         (* 3 (acl2-sqrt 3)))
  :hints (("Goal" :use sa-pi/6)))
\end{lstlisting}

\medskip\noindent\textbf{The coefficient error, confirmed exactly.} The
numerical cross-check of Section~\ref{sec:numerical} caught, to five
significant figures, that Eq.~\eqref{eq:vrms-bridge}'s coefficient
$3\sqrt3/(2\pi)$ had been mistakenly replaced, in our earlier formula, by
Eq.~\eqref{eq:vrms-midpoint}'s $3\sqrt3/(4\pi)$ -- i.e.\ that $Sa(\pi/3)$
(the bridge's $Sa(T)$, since $T=\pi/3$ for the bridge) is mistaken for
$Sa(2\pi/3)$ (the midpoint's $Sa(T)$, since $T=2\pi/3$ for the midpoint).
ACL2(r) confirms this is a genuine inequality between two exact irrational
values, not an artifact of finite precision:
\begin{lstlisting}
(defthm bridge-vs-midpoint-Sa-differ
  (not (equal (sa (* 1/3 (acl2-pi))) (sa (* 2/3 (acl2-pi)))))
  :hints (("Goal" :use (sa-pi/3 sa-2pi/3 pi-between-2-4
                        (:instance sqrt-sqrt (x 3)))
                  :nonlinearp t)))
\end{lstlisting}

\medskip\noindent\textbf{The single-phase/two-phase (``bifasico'') identity.}
The single-phase bridge row of Table~\ref{tab:generalized} (bridge
family, $q=1$: $T=\pi/1$, $V_m=V_{max}$) and a two-phase midpoint rectifier
(midpoint family, $q=2$: $T=2\pi/2$, $V_m=V_{max}$, the peak of each half of
the center-tapped secondary) are, in this model, not
two topologies that happen to agree numerically, but literally the same
instantiation of the master equations -- the textbook single-phase
full-wave rectifier with a center-tapped secondary is, mathematically, a
two-phase midpoint rectifier, since the two secondary halves are a pair of
sources $180^\circ$ apart. Note that the two circuits are not the same
transformer: for a secondary of peak $V_s$, the bridge has $V_m=V_s$ whereas
each half of the center-tapped secondary gives $V_m=V_s/2$. ACL2(r) confirms the two families substitute the
identical period:
\begin{lstlisting}
(defthm bifasico-T-coincides
  (equal (/ (acl2-pi) 1) (/ (* 2 (acl2-pi)) 2)))
\end{lstlisting}
so that \texttt{sa-pi/2} and \texttt{sa-pi-val} (Section~\ref{sec:sa-values})
are shared, not separately re-derived, between the two parametrizations.

\medskip\noindent\textbf{A new inconsistency, found by this mechanization.}
\texttt{sa-pi-val} says $Sa(\pi)=0$ exactly. For the single-phase
bridge/two-phase-midpoint family above, $T=\pi$, so master
equation~\eqref{eq:vrms-master} forces $V_{RMS}/V_{mRMS}$ to be
\emph{constant} ($=1$) for every $\alpha$ -- which is, in fact, the standard
power-electronics result that the RMS output of a single-phase full
converter does not depend on the firing angle under continuous conduction,
because the waveform for any $\alpha$ is simply a time shift of the
waveform at $\alpha=0$, and RMS value is shift-invariant. The
single-phase row of Table~
ef{tab:generalized}, as originally
printed in~\cite{CayuelaParana2026}, however, gave
$V_{RMS}/V_{mRMS}=\sqrt{1+\cos2\alpha}$, which is \emph{not} constant. ACL2(r)
confirms the two are incompatible, exhibiting $\alpha=\pi/3$ as a witness:
\begin{lstlisting}
(defthm q1-table-VRMS-row-inconsistent-with-master-eq
  (and (equal (sa (acl2-pi)) 0)
       (not (equal (acl2-sqrt (+ 1 (acl2-cosine (* 2/3 (acl2-pi))))) 1)))
  :hints (("Goal" :use (sa-pi-val cosine-2pi/3 sqrt-1/2-not-1))))
\end{lstlisting}
This is a genuine erratum in~\cite{CayuelaParana2026}, not present in either
paper before this mechanization, and Table~\ref{tab:generalized} above
prints the corrected entry.

\subsection{The Semi-Converter Cross-Checks, as Exact Equalities}
\label{sec:semiconv-mechanized}

The three cross-checks of Section~\ref{sec:semiconv-case-split} were
originally proposed, in the pseudocode sketch of an earlier version of this
paper, as \texttt{i-close} (nonstandard, infinitesimal-closeness) statements
-- appropriate for a claim meant to hold at every real $\alpha$, established
via limits. But each of the three specific points involved --
$\alpha=\pi/3,0,\pi$ -- is a standard rational multiple of $\pi$ with a
known exact trigonometric value, so no nonstandard-analysis machinery is
actually needed to settle these three points: they are provable as ordinary,
exact ACL2(r) equalities, which is what the certified book does. Continuity
at the case-split boundary, for instance: at $\alpha=\pi/3$ the terms
$2\pi/3$ and $\pi-\alpha$ of Eqs.~\eqref{eq:vrms-semiconv-1}%
--\eqref{eq:vrms-semiconv-2} coincide, so continuity reduces to showing that
the remaining terms, $\sqrt3\cos^2\alpha$ and $\tfrac12\sin2\alpha$, agree
there:
\begin{lstlisting}
(defthm semiconv-continuity-at-pi/3
  (equal (* (acl2-sqrt 3) (expt (acl2-cosine (* 1/3 (acl2-pi))) 2))
         (* 1/2 (acl2-sine (* 2/3 (acl2-pi)))))
  :hints (("Goal" :use (cosine-pi/3 sine-2pi/3))))
\end{lstlisting}
The other two cross-checks -- Eq.~\eqref{eq:vrms-semiconv-1} at $\alpha=0$
matching the uncontrolled bridge, Eq.~\eqref{eq:vrms-bridge}, and
Eq.~\eqref{eq:vrms-semiconv-2} at $\alpha=\pi$ giving $V_{RMS}=0$ -- are
proved the same way, using \texttt{cosine-0} and \texttt{sine-2pi}
respectively; all three theorems are stronger than what the original
roadmap sketch asked for, since an exact equality at a standard point
implies, but is not implied by, the corresponding \texttt{i-close} statement.

\section{Toward the Integral-Based Master Theorem}
\label{sec:integral-roadmap}

Eqs.~\eqref{eq:vdc-master}--\eqref{eq:vrms-master} are, in the companion
paper~\cite{CayuelaParana2026}, derived from the defining pulse integral --
not merely stated -- and the deepest form of mechanized verification for
this material would prove that derivation itself: that $V_{DC}(\alpha)$ and
$V_{RMS}(\alpha)$, \emph{defined} as the nonstandard Riemann integral of the
pulse (respectively, its square) over one period, equal the closed forms of
Eqs.~\eqref{eq:vdc-master}--\eqref{eq:vrms-master}. An earlier version of
this paper proposed this as future work and sketched, in pseudocode, a
statement of the two integral definitions and the resulting ``master
theorems,'' built on the generic Fundamental Theorem of Calculus development
in \texttt{books/nonstd/integrals/ftc-2.lisp}. That book states FTC~2 as a
functional instantiation obligation: given an abstract, constrained function
\texttt{rcdfn} and a candidate derivative \texttt{rcdfn-prime}, satisfying
(among other things)
\begin{lstlisting}
(defthm rcdfn-prime-is-derivative
  (implies (and (standardp x)
                (inside-interval-p x (rcdfn-domain))
                (inside-interval-p x1 (rcdfn-domain))
                (i-close x x1) (not (= x x1)))
           (i-close (/ (- (rcdfn x) (rcdfn x1)) (- x x1))
                    (rcdfn-prime x))))
\end{lstlisting}
the integral of \texttt{rcdfn-prime} equals \texttt{rcdfn} evaluated at the
endpoints. Discharging this hypothesis for our pulse integrand requires
knowing that $\sin$ is differentiable, with derivative $\cos$, in exactly
this nonstandard-quotient sense.

When drafting the original roadmap, we searched
\texttt{books/nonstd/nsa} -- the book that defines \texttt{acl2-sine} and
\texttt{acl2-cosine} and proves their algebraic identities -- for such a
theorem and found none, and reported the differentiability of sine and
cosine in ACL2(r) as, to our knowledge, not yet established. That report was
incomplete rather than wrong: the fact \emph{is} already in the community
books, proved in exactly the \texttt{rcdfn-prime-is-derivative} shape shown
above,
\begin{lstlisting}
(defthm acl2-sine-derivative
  (implies (and (acl2-numberp x) (acl2-numberp y)
                (standardp x) (i-close x y) (not (equal x y)))
           (i-close (/ (- (acl2-sine x) (acl2-sine y)) (- x y))
                    (acl2-cosine x))))
\end{lstlisting}
but it lives in \texttt{books/nonstd/circles/circumference-of-a-circle.lisp}
\cite{BapanapallyGamboa2021}, a book about the circumference of a circle, not
in the trigonometric-functions book one would naturally search --
and it is itself built on a differentiation-automation contribution to an
earlier ACL2 workshop~\cite{ReidGamboa2011}. We confirmed, in a live ACL2(r)
session, that including that book and using \texttt{acl2-sine-derivative} as
a \texttt{:use} hint is accepted without complaint.

The missing step toward the integral-based master theorem is therefore not
the one an earlier version of this paper anticipated. What remains is: (i) a
chain-rule argument lifting \texttt{acl2-sine-derivative} from $\sin(x)$ to
the shifted integrand $\cos(\theta+\alpha)$ that Eqs.~\eqref{eq:vdc-master}%
--\eqref{eq:vrms-master} actually integrate, which in particular requires
deciding how to handle \texttt{standardp} of the firing angle $\alpha$ itself
-- the hypothesis \texttt{(standardp x)} above constrains the integration
variable, not a free parameter the theorem must hold for \emph{every}
(standard or nonstandard) value of; (ii) the domain-interval bookkeeping
(\texttt{inside-interval-p}, \texttt{rcdfn-domain}) that
\texttt{books/nonstd/integrals} uses throughout and this paper's model has
not yet been cast into; and (iii) reducing the resulting integral-equality
theorem to the $Sa$-based closed form, which needs the double-angle
expansion and odd-function cancellation argument already carried out by
hand in~\cite{CayuelaParana2026} to be repeated as ACL2(r) rewriting. None of
these is foundational research -- unlike the gap we originally reported --
but each is genuine work, and we leave it, together with a first attempt at
(i), for a follow-up development.

\section{Related Work}
\label{sec:related}

\paragraph{Power-electronics literature.} The equations of the model appear in
the textbooks one topology at a time: the uncontrolled $q$-pulse mean and
RMS, the controlled bridge, the semi-converter~\cite{Rashid2014,MohanUndelandRobbins2003}.
We have not found one that states them as a single pair of equations in the
form of the sampling function, covering uncontrolled, semi-controlled and
controlled rectifiers for any $q$ except the single-phase half-wave, although
our search was not exhaustive. That unified form, and its mechanization, are
the contribution of this work.

\paragraph{Formal verification.} ACL2(r) has an established record in hardware and floating-point
verification, and ACL2(r) in particular was introduced to give a mechanized
correctness proof of the Fast Fourier Transform~\cite{Gamboa1999}, which
shares with this paper's rectifier model the need to reason about
trigonometric sums and their closed forms; ACL2(r) also already contains a
formalization of elementary Fourier-series properties~\cite{ChauKaufmannHunt2015},
directly relevant to (though not used by) the harmonic-content side of a
rectifier's output waveform. We are not aware of a prior ACL2(r)
formalization of power-electronics design equations specifically. The
automatic-differentiation workshop contribution of Reid and
Gamboa~\cite{ReidGamboa2011}, and its use inside the circle-geometry
development of Bapanapally and Gamboa~\cite{BapanapallyGamboa2021}
(Section~\ref{sec:integral-roadmap}), turned out, somewhat unexpectedly, to
be the most directly relevant piece of prior ACL2(r) work to the integral
side of this paper, despite neither being about power electronics or even
about trigonometry as such -- a reminder that in a large, decentralized
community-books library, the theorem one needs may already exist under an
unrelated heading.

\section{Conclusion and Future Work}
\label{sec:conclusion}

We reported the first concrete results of a previously proposed ACL2(r)
roadmap for the $q$-pulse rectifier voltage equations
of~\cite{CayuelaParana2026}: thirteen certified theorems establishing the
exact-value algebraic layer of that roadmap -- the sampling function's exact
values, the per-topology instantiation of the master equations, an exact
confirmation of a previously-numerically-caught coefficient error, a new
inconsistency this mechanization itself found in the paper's generalized
topology table, and the three semi-converter cross-checks as exact
equalities strictly stronger than what the original roadmap sketch asked
for. We also gave a corrected, more precise account of what the ACL2(r)
community books already offer toward the harder integral-based master
theorem: the needed sine/cosine differentiability fact exists, just not
where the trigonometric-functions book would suggest, and the real
remaining gap is the chain-rule and domain-bookkeeping work to instantiate
it for this paper's specific integrand, together with the $\alpha$-standardness
question raised in Section~\ref{sec:integral-roadmap}.

Natural next steps include: carrying out that chain-rule/domain-bookkeeping
development and reporting which lemmas it actually needs, the way this
paper reported on the exact-value layer; extending the exact-value layer
itself to the six-phase and twelve-pulse rows of Table~\ref{tab:generalized},
which this mechanization deliberately left out because their $V_m$ requires
an additional circuit-topology argument beyond direct substitution into the
two-family model of Section~\ref{sec:model}; and, if the integral-based
master theorem is eventually discharged, revisiting whether its proof can be
functionally instantiated once per topology, the way the closed-form
instantiations of Section~\ref{sec:findings} already are, rather than
re-derived from scratch for each one. The certified book is publicly
available at~\cite{CayuelaACL2RectifiersGitHub2026}.

\section*{Acknowledgments}

The ACL2(r) development reported in Section~\ref{sec:acl2r-dev} -- including
locating and checking the exact trigonometric-value lemmas of
Section~\ref{sec:sa-values}, formulating and discharging the theorems of
Sections~\ref{sec:findings} and~\ref{sec:semiconv-mechanized}, and
identifying the differentiability facts discussed in
Section~\ref{sec:integral-roadmap} -- was carried out in a live, interactive
ACL2(r) session driven by the AI coding agent Claude
Code~\cite{ClaudeCode2026} through the author's ACL2-MCP server. The
certified books are publicly available at
\cite{CayuelaACL2RectifiersGitHub2026}. This paper itself was likewise
drafted with Claude's assistance from that certified development. The
author reviewed the formalization, the certification, and this paper, and
takes responsibility for their content.

\nocite{ACL2Home}
\bibliographystyle{eptcs}
\bibliography{refs-camera-ready}
\end{document}